\pdfoutput=1
\documentclass[twocolumn,preprintnumbers,superscriptaddress,aps]{revtex4-1}

\usepackage{amsthm,amsmath,amssymb,physics,mathtools}
\usepackage{bbm}

\usepackage{array,esint}

\usepackage{hyperref}
\hypersetup{
    colorlinks = true,       
    linkcolor = red,          
    citecolor = magenta,        
    filecolor=red,      
    urlcolor= cyan           
}

\usepackage{graphicx}
\graphicspath{ {TBA-PRL/} }
\usepackage{xcolor}
\usepackage{dsfont}
\usepackage{mathtools}

\newcommand{\beq}{\begin{equation}}
\newcommand{\eeq}{\end{equation}}
\newcommand{\bea}{\begin{equation} \begin{aligned}}
\newcommand{\eea}{\end{aligned} \end{equation}}

\renewcommand{\arraystretch}{1.2}
\usepackage{comment}

\begin{document}

\title{Giant Gravitons and Ten-Dimensional Conformal Symmetry}
\author{Frank Coronado}
\affiliation{Instituto de F\'isica Te\'orica, UNESP -- Univ. Estadual Paulista,\\
ICTP South American Institute for Fundamental Research,\\
Rua Dr. Bento Teobaldo Ferraz 271, 01140-070, S\~ao Paulo, SP, Brasil}
\author{Shota Komatsu}
\affiliation{Abdus Salam Centre for Theoretical Physics, Imperial College London, London SW7 2AZ, United Kingdom}
\date{\today}

\begin{abstract}
We derive new compact expressions for the loop-integrands of correlation functions involving giant gravitons and half-BPS single-trace operators in $\mathcal{N}=4$ super Yang–Mills theory. Using twistor methods and open–closed–open triality, we obtain dual matrix integral representations for the four-point integrands up to three loops. We then find that, at large $N$, the integrands for all subdeterminant and single-trace operators can be resummed into a single compact expression in terms of the embedding coordinates of four-dimensional defects in a ten-dimensional conformal field theory. We also show that, in the ten-dimensional null limit, the correlator factorizes into two ``giant octagons''. Our result extends the defect description and hidden ten-dimensional symmetry of giant gravitons, previously explored primarily in supergravity, to small gauge coupling. 
\end{abstract}
\makeatletter
\newcommand{\GiantAffilMark}[1]{%
  \ifcase#1\relax\or\ensuremath{\Delta}\or\scalebox{1.30}{\ensuremath{\rho}}\else#1\fi}
\def\@affilcomma#1#2{%
  \GiantAffilMark{#1}\@ifx{\relax#2}{}{,\,\@affilcomma{#2}}}
\let\letter@affilfont\frontmatter@affiliationfont
\def\frontmatter@affiliationfont{%
  \letter@affilfont
  \def\@makefnmark{\textsuperscript{\GiantAffilMark{\@thefnmark}}}}
\makeatother
\maketitle

\section{Introduction}
$\mathcal{N}=4$ super Yang--Mills theory (SYM) is the maximally
supersymmetric gauge theory in four dimensions. Its rich mathematical
structure extends well beyond protected observables, as exemplified by
integrability at finite coupling~\cite{Beisert:2010Integrability,Gromov:2013pga}
 and the Amplituhedron for gluon scattering amplitudes~\cite{Arkani-Hamed:2013jha}. A particularly striking recent discovery is the
\emph{hidden ten-dimensional symmetry}~\cite{Caron-Huot:2018kta,Caron-Huot:2021usw} of correlation
functions of half-BPS single-trace operators, which are dual to the graviton multiplet and its Kaluza-Klein tower in $AdS_5\times S^5$. This symmetry can be made manifest by considering the master operator,
\beq\label{eq:Otrace}
\mathbb{O} = e^{Q^{A}_{\alpha}\theta^{\alpha}_{A}}\,\sum_{k=1}^{\infty}\frac{1}{k}\tr\left[(y\cdot \Phi(x))^k\right] \quad \text{with }y\cdot y=0
\eeq
which resums all single-trace BPS operators with arbitrary charge, as well as their (chiral) superdescendants. 

At large $N$ and weak coupling, the correlation functions of $\mathbb{O}$, computed in the self-dual sector of the theory (SDYM),  take the ten-dimensional symmetric form:
\begin{align}\label{eq:0giants}
\langle\mathbb{O}_1\cdots\mathbb{O}_5\rangle\big{|}_{\theta^4} &\sim \frac{\mathcal{I}_{5,1}}{N^3} \frac{1}{\prod_{i<j}\langle ij\rangle} \\
\langle\mathbb{O}_1\cdots\mathbb{O}_6\rangle\big{|}_{\theta^8}&\sim\frac{\mathcal{I}_{6,2}}{N^4} \frac{\langle 12 \rangle\langle 34 \rangle\langle 56 \rangle\,+\,\text{14 pairings}}{\prod_{i<j}\langle ij\rangle} \nonumber\,.
\end{align}
where $\langle ij\rangle$ is the squared {\it ten-dimensional} distance, which combines the spacetime and R-symmetry distances, $x_{ij}^2 \equiv (x_i-x_j)^2$ and $y_{ij}^2 \equiv (y_i-y_j)^2$:
\beq
\langle ij\rangle \equiv  x_{ij}^2 +y_{ij}^2=(Z_i-Z_j)^2\,.  
\eeq
Here, $Z_i$'s are embedding coordinates for 10d CFT, $Z \equiv  (\frac{1+x^2}{2},\frac{1-x^2}{2},x^{\mu},y^I)$.
The symbol \(\sim\) suppresses overall factors independent of the single-trace kinematics.
More precisely, this is a symmetry of the top component of the $n$-point supercorrelator, proportional to the susy invariant $\mathcal{I}_{n,n-4}$ with Grassmann degree $4(n-4)$. Furthermore, this $n$-point correlator in SDYM contains the $(n-4)$-loop integrands of the four-point correlator in the full theory. Therefore we can view this as a hidden symmetry of planar SYM at the loop-integrand level.

The question that motivates our work is the following: 
\begin{itemize}
\item[] {\it Does this hidden symmetry persist for heavy half-BPS operators, dual to D-branes or backreacted geometries?}
\end{itemize}

In this Letter, we consider a class of heavy operators obtained by exponentiation of the single-trace operator:
\beq
\mathbb{D} = e^{-\mathbb{O}}\,\quad \text{and}\quad \mathcal{D}\equiv\mathbb{D}|_{\theta=0}=\det(1-y\cdot\Phi(x)) 
\eeq
This determinant operator serves as a generating function of Schur polynomial operators in antisymmetric representations, with scaling dimensions bounded by $N$. At charges of order $N$, these operators describe (non-maximal) giant gravitons, D3-branes wrapping an $S^3$ inside $S^5$~\cite{McGreevy:2000cw,
Balasubramanian:2001nh,Corley:2001zk}.

We show that the  integrands retain ten-dimensional conformal symmetry in the presence of two giant gravitons:
\begin{align}\label{eq:2giants}
\frac{\langle\mathbb{D}_1 \mathbb{D}_2\mathbb{O}_3\cdots \mathbb{O}_5\rangle\big{|}_{\theta^4}}{\langle \mathcal{D}_1 \mathcal{D}_2\rangle} &\sim \frac{\mathcal{I}_{5,1}}{N^2}\frac{1}{\prod\limits_{i}[ii]\prod\limits_{i<j}\langle ij\rangle}\\
\frac{\langle\mathbb{D}_1 \mathbb{D}_2\mathbb{O}_3\cdots \mathbb{O}_6\rangle\big{|}_{\theta^8}}{\langle \mathcal{D}_1 \mathcal{D}_2\rangle} &\sim \frac{\mathcal{I}_{6,2}}{N^3}\frac{ \langle 34\rangle [56]+[34]\langle 56\rangle\,+\, 2\text{ pairings}}{\prod\limits_{i}[ii]\prod\limits_{i<j}\langle ij\rangle}\nonumber
\end{align}
The products run over the light operators \(i,j\geq3\) and $[ii]$ is defined by
\beq\label{eq:selfimage}
[ii] \equiv 4\left(\frac{x_{1i}^2x_{2i}^2}{x_{12}^2}- \frac{\langle 1i\rangle\langle 2i\rangle}{\langle 12\rangle}\right)
\eeq
The key observation is that $[ij]$ admits a simple geometric
interpretation as the squared ten-dimensional distance between
point $i$ and the mirror image of $j$ under reflection (to be denoted by $\sigma_{12}$) across the
four-dimensional conformal defect defined by the two giant gravitons, 
\beq
[ij]=(Z_i-Z_{j^{'}})^2\quad\text{with }Z_{{j}^{'}}\equiv\sigma_{12}\,Z_j
\eeq
See Section \ref{sec:gg-geometry} for details. Evidence for this
symmetry at weak coupling was previously found
for maximal giants through two
loops~\cite{Chen:2025yxg,Wu:2025ott,Chen:2026ium}.
Here we establish it for the full generating
function, including non-maximal giants. 

For four giants, we consider the simplest configuration
of two disconnected pairs, $(12)$ and $(34)$, each
defining its own conformal defect. The two pairs are
then connected through the insertion of lighter single-trace operators
that couple to both defects. At leading order in $1/N$,
we obtain the following normalized correlators 
\begin{align}\label{eq:4giants}
 \frac{\left.\langle
 \mathbb D_1\cdots\mathbb D_4\mathbb O_5
 \rangle\right|_{\theta^4}}
 {\langle \mathcal{D}_1\cdots \mathcal{D}_4\rangle}
 &\sim
 \frac{\mathcal I_{5,1}}{N}
 \frac{1}{[55]_{12}[55]_{34}}\,,\\
 \frac{\left.\langle
 \mathbb D_1\cdots\mathbb D_4
 \mathbb O_5\mathbb O_6
 \rangle\right|_{\theta^8}}
 {\langle \mathcal{D}_1\cdots \mathcal{D}_4\rangle}
 &\sim
 \frac{\mathcal I_{6,2}}{N^2}
 \frac{[56]_{12|34}+[56]_{34|12}
       +\mathcal W_{1234}\langle56\rangle}
 {\langle56\rangle\displaystyle\prod_{i=5,6}
 [ii]_{12}[ii]_{34}}\,,\nonumber
\end{align}
Here $[56]_{12|34}$ measures the squared distance
between the images of points $5$ and $6$ under the
reflections associated with defects $(12)$ and $(34)$,
respectively, while $\mathcal W_{1234}$ depends
only on the four giants.

Remarkably, Eqs. \eqref{eq:0giants}, \eqref{eq:2giants} and \eqref{eq:4giants} emerge from three different large-\(N\) saddles of the same finite-\(N\) matrix integral. We further extend the two-giant results to three loops in section \ref{sec:saddles}. 
 
\section{From determinants to loop integrands}
\label{sec:integrands}

The starting point for all three correlators in
Eqs.~\eqref{eq:0giants}, \eqref{eq:2giants}
 and \eqref{eq:4giants}, is the same $n$-point function
of superdeterminants in the self-dual sector (SDYM)
with gauge group $U(N)$,
\beq
 G_n=\langle\mathbb D_1\cdots\mathbb D_n\rangle_{\rm SDYM}.
 \label{eq:Gncorrelator}
\eeq
Indeed, since $\mathbb D_i=e^{-\mathbb O_i}$, any
determinant can be converted into a single trace
through the replica trick~\cite{Caron-Huot:2023wdh}.
We introduce $m_i$ copies of the determinant at
point $i$ and analytically continue in $m_i$ to
take the limit
\begin{equation}
 \mathbb O_i=-\log\mathbb D_i
 =\lim_{m_i\to0}\frac{1-\mathbb D_i^{m_i}}{m_i}.
 \label{eq:replica}
\end{equation}
It thus suffices to consider correlators of
superdeterminants. Furthermore, the loop integrands
are obtained by extracting specific Grassmann
components of Eq.~\eqref{eq:Gncorrelator}.

\paragraph*{\textbf{\upshape Lagrangian insertions.}}
In the Chalmers--Siegel formulation~\cite{Chalmers:1996rq}, the action of the full $\mathcal{N}=4$ SYM can be expressed as the action of SDYM plus an integral of a  chiral
Lagrangian insertion,
\begin{equation}
 S_{\rm SYM}=S_{\rm SDYM}
 +g^2\!\int\!\frac{d^4x}{\pi^2}\,\mathcal L_{\rm int}(x),
 \qquad g^2=\frac{g_{\rm YM}^2N}{(4\pi)^2}.
 \label{eq:action}
\end{equation}
The charge-two term in eq.~\eqref{eq:Otrace} generates
the chiral part of the stress-tensor multiplet, and contains the chiral Lagrangian
\(\mathcal L_{\rm int}\) as the top component. We can extract it by doing the $\theta$ and $y$ projections:
\begin{equation}
 \left.\mathbb D\right|_{\theta^4}
 =-\frac{\theta^4}{N}\mathcal L_{\rm int}+\cdots,\qquad
 \left.\mathbb O\right|_{\theta^4}
 =+\frac{\theta^4}{N}\mathcal L_{\rm int}+\cdots .
 \label{eq:top-det}
\end{equation}
where we use the short-hand notation:
$\theta^4\equiv \tfrac12(\theta\cdot y\cdot\theta)^2$. The rest of the small $y$-series of $\mathbb{O}|_{\theta^4}$ corresponds to higher Kaluza-Klein modes in supergravity. 
\paragraph*{\textbf{\upshape Four-point integrands.}}  For the $\ell$-loop integrand we consider $n=4+\ell$ and extract the top component of the supercorrelator:
\begin{equation}
\left.G_{4+\ell}\right|_{\theta^{4\ell}}
 =\mathcal I_{4+\ell,\ell}\times C_{4+\ell,\ell}.
 \label{eq:top}
\end{equation}
Due to supersymmetry the maximum Grassmann degree is $4(n-4)$ instead of $4n$. The first factor $\mathcal{I}$ is the unique susy invariant at this maximal degree, ~\cite{Chicherin:2015bza,Eden:2011we}, and the second factor $C$ is a bosonic coefficient carrying all the $N$ dependence and dynamics of the correlator.

The Grassmann projection to extract the loop integrands acts on the susy invariant as: 
\begin{equation}
 \left.\mathcal I_{4+\ell,\ell}\right|_{\theta_1=\cdots=\theta_4=0}=B_{1234}\prod_{i=5}^{4+\ell}\theta_i^4,
 \label{eq:top-product}
\end{equation}
where \(B_{1234}\) is the four-point Ward factor given
in Appendix~\ref{app:finite}. From the supercorrelator we obtain the loop integrand of scalar determinants $\mathcal{D}_i$:  
\begin{equation}
 \begin{aligned}
 &\left\langle\mathcal D_1\cdots\mathcal D_4
 \prod_{i=5}^{4+\ell}\mathcal L_{\rm int}(x_i)
 \right\rangle_{\rm SDYM}=(-N)^\ell B_{1234}\,
C_{4+\ell,\ell}\big{|}_{y_i=0\quad\atop i=5,6,\cdots}.
 \end{aligned}
 \label{eq:top-projection}
\end{equation}
To recover the full SYM correlator, we integrate over
each Lagrangian insertion point with measure
$d^4x_i/\pi^2$ and multiply the result by the coupling
factor $(-g^2)^\ell/\ell!$ arising from the expansion
of $e^{-S_{\rm SYM}}$. Thus, at one and two loops,
the entire calculation reduces to finding 
$C_{5,1}$ and $C_{6,2}$ for the correlator of
superdeterminants.

Finally, to obtain the integrands involving single traces we can apply the replica
limit~\eqref{eq:replica} directly to the bosonic
coefficients $C_{4+\ell,\ell}$ computed with
replicated determinants.

\section{The dual matrix integral at finite \texorpdfstring{\(N\)}{N}}\label{sec:finite}
The open-open duality of ~\cite{Caron-Huot:2023wdh,Jiang:2019xdz,
Gopakumar:2022djw} equates the  correlator of $n$ determinants in $U(N)$ SDYM with a Gaussian integral over an $n\times n$ matrix $\rho$, with a determinant insertion to the power $N$: 
\beq
 G_n=\frac1{\mathcal M_n}\!\int
 [d\rho]\,
e^{N\sum\limits_{i<j}^{n}\frac{\rho_{ij}\rho_{ji}}{d_{ij}}}
 \det(\mathbf1-\bar\Delta\bar\rho)^N
 \label{eq:dual}
\eeq
where the scalar propagator and the measure of integration are: 
\beq
d_{ij}\equiv\frac{-y_{ij}^2}{x_{ij}^2}\quad\text{ and }\quad [d\rho]\equiv\prod_{i<j}^n d\rho_{ij}d\rho_{ji}/\pi
\eeq
The integration contour is chosen such that
$\rho_{ij}\rho_{ji}/d_{ij}$ is real and negative. The normalization $\mathcal{M}_n$ is the same Gaussian integral but without the determinant and evaluates to $\mathcal{M}_n=\prod_{i<j}(d_{ij}/N)$. The matrix inside the determinant has size $n(n-1)$  and its matrix elements are labeled by pairs of distinct points, $ij$ and $kl$, as:
\begin{equation}
 (\bar\Delta\bar\rho)_{ij,kl}
=\delta_{jk}\Delta^j_{il}\rho_{kl},\qquad
 \Delta^j_{il}=1+R^j_{il\mu_j}.
\label{eq:transition}
\end{equation}
A key step in deriving this matrix duality~\cite{Caron-Huot:2023wdh} was to work in the twistor space formulation of SDYM, in an axial gauge that renders its action Gaussian, as in the derivation of the MHV rules~\cite{Cachazo:2004kj,Boels:2007qn}. The determinant $\mathbb{D}$ has support over a superline in twistor space. On the twistor line $j$, the propagator $\Delta^{j}_{il}$ connects two special points where gauge-field propagators attach, coming from other twistor lines $i$ and $l$. The Grassmann dependence is carried by the 3-point invariant $R^{j}_{il\mu_j}$~\cite{Chicherin:2014uca}, which also appears in MHV form factors of half-BPS operators~\cite{Basso:2023bwv}.
 
Furthermore, reducing to scalar determinants in SDYM by setting $\theta=0$, all propagators
become one and the $(\bar{\Delta}\bar{\rho})$-determinant reduces to:
\beq
\det(\mathbf{1}_{n(n-1)}-\bar{\Delta}\bar{\rho}) \overset{\theta_i=0}{=}  \det(\mathbf{1}_{n}-\rho) 
\eeq
On the right-hand side $\rho$ stands for $n\times n$ matrix with elements $\rho_{ij}$ and zero diagonal elements $\rho_{ii}=0$. Thus Eq.~\eqref{eq:dual} reduces to the matrix
integral for the free scalar sector
of Refs.~\cite{Jiang:2019xdz,Chen:2019gsb,Caron-Huot:2023wdh}.

\paragraph*{\textbf{\upshape Gauge independence.}}
A complication of the twistor formulation is the
dependence on auxiliary reference data.  The auxiliary point $\mu_j$ removes a zero mode of the kinetic operator on line $j$, and its dependence drops out when rescaling the $\rho$ variables \cite{Caron-Huot:2023wdh}. On the other hand, the endpoints of  the propagator $\Delta^j_{il}$ still depend on the
reference twistor $Z_*$ that fixes the axial gauge. When these endpoints coincide, individual $R$-invariants
develop spurious poles. In Ref.~\cite{Caron-Huot:2023wdh}, their cancellation
at order $\theta^4$ (NMHV)  was made
manifest using identities among
$R$ invariants together with Schwinger-Dyson
equations of the bosonic matrix integral.
Following the same strategy, we obtain manifestly
gauge-independent expressions at finite $N$ for the
five- and six-point top components, which occur at
orders $\theta^4$ and $\theta^8$, respectively.

\newcommand{\avgrho}[1]{\left\langle\!\left\langle #1\right\rangle\!\right\rangle}
To introduce these results we define the bosonic matrix integral with extra $\rho$-dependent insertion $F$: 
\begin{equation}
 \avgrho{F(\rho)}_n=\frac{1}{\mathcal M_n}\!\int[d\rho]\,
 e^{N\sum_{i<j}\rho_{ij}\rho_{ji}/d_{ij}}
 \det(\mathbf1_n-\rho)^N F(\rho) .
 \label{eq:rho-avg}
\end{equation}
In particular, for $F=1$ we recover the bosonic matrix integral: \(\avgrho{1}_n=\langle\mathcal D_1\cdots
\mathcal D_n\rangle\). 

\paragraph*{\textbf{\upshape Five and six points.}}
Both results involve the totally antisymmetric
combination
\begin{equation}
 f_{ijk}=\rho_{ij}\rho_{jk}\rho_{ki}
          -\rho_{ik}\rho_{kj}\rho_{ji}.
 \label{eq:triangle}
\end{equation}
At five points the insertion is quadratic in $f$.
In our conventions the result of Ref.~\cite{Caron-Huot:2023wdh} reads
\begin{equation}
 C_{5,1}=-\frac{N^2}{\displaystyle\prod_{i<j}y_{ij}^2}
 \frac{\avgrho{f_{134}f_{245}}_5}
 {(d_{12}d_{35})^{-1}-(d_{15}d_{23})^{-1}} .
 \label{eq:C51}
\end{equation}
At six points we obtain the $\mathrm{N}^2\mathrm{MHV}$
top component from an insertion quartic in $f$,
\begin{equation}
 C_{6,2}=-\frac{N^4}{2\displaystyle\prod_{i<j}y_{ij}^2}
 \avgrho{P_{\rm even}+P_{\rm odd}}_6 .
 \label{eq:C62}
\end{equation}
The even part is a sum over the 15 pairings
$(ij)(kl)(mn)$ of the six labels,
\beq
 P_{\rm even}=-\!\sum_{\rm pairings}
 y_{ij}^2 y_{kl}^2 y_{mn}^2\big[f_{ikm}f_{iln}f_{jkn}f_{jlm}+(m\leftrightarrow n)\big].
 \label{eq:even}
\eeq
The two products related by $m\leftrightarrow n$ enter
$P_{\rm even}$ with the same sign. In $P_{\rm odd}$ their
difference is weighted by oriented six-point volumes
in spacetime and R-symmetry space. In Appendix~\ref{app:finite}
we give $P_{\rm odd}$ explicitly.

Lastly, for the Lagrangian projection in Eq.~\eqref{eq:C62}, we first cancel the $y$-poles and then take the limit $y_5=y_6=0$. Furthermore,  only the even part survives this
projection at any $N$.
\section{Large-\texorpdfstring{\(N\)}{N} saddles}
\label{sec:saddles}
The rank \(N\) of the gauge group now appears as a
coupling controlling the action of the \(\rho\)-matrix
model. At large \(N\) and fixed \(n\), this allows for
a saddle-point evaluation of the matrix integral.
In general, several saddle points contribute to the
full correlator. However, by taking different kinematical
limits we can make one or another saddle point
dominant. This establishes a correspondence between
the number of heavy giants and individual saddle
points of the same generating function.

Here we first present this analysis for the two- and
three-point functions, which, due to their half-BPS
condition, do not carry any Grassmann dependence.
Nevertheless, their dual matrix integrals already have
nontrivial saddle points. We use them to derive the
effective propagators that provide the ten-dimensional
poles of the loop integrands we compute below.

\paragraph*{\textbf{\upshape Two-point function.}}
For \(n=2\) the evaluation
of Eq.~\eqref{eq:rho-avg} is straightforward. Expanding
\((1-\rho_{12}\rho_{21})^N\) and integrating term by
term gives the finite-\(N\) result
\begin{align}
\label{eq:gg-exact}
\left\langle\,\mathcal{D}_1\mathcal{D}_2\,\right\rangle= \sum_{k=0}^{N} \frac{N!}{(N-k)!} \left(\frac{d_{12}}{N}\right)^k
 \end{align}
We can consider two different limits according to
which operators dominate the sum. The ratio of
successive terms is \(d_{12}(1-k/N)\). For fixed
\(0<d_{12}<1\) the dominant charges are of order
one. For fixed \(d_{12}>1\) the sum peaks at
\(k/N\simeq1-1/d_{12}\), describing a pair of giants.
The maximal term dominates for \(d_{12}\gg N\).
In the light and maximal limits, respectively, we find
\begingroup
\medmuskip=1mu \thickmuskip=2mu
\beq\label{eq:twopointlargeNc1}
\langle \mathcal{D}_1\mathcal{D}_2 \rangle
\simeq \begin{cases} \frac{1}{1-d_{12}} -\frac{1}{N} \frac{d_{12}^2}{(1-d_{12})^3}+\cdots \;\;\text{with }N\gg1> d_{12}
\\[5pt]
e^{-N}\,N^{1/2}\sqrt{2\pi}\,\left(d_{12}\right)^{N} \quad\text{with }d_{12}\gg N\gg 1
\end{cases}
\eeq
\endgroup

This analysis can also be reproduced by a saddle-point
approximation of the matrix integral at large \(N\).
For this purpose we define the effective action
\beq\label{eq:Sn2action}
S_{n=2}[\rho] = \frac{\rho_{12}\rho_{21}}{d_{12}}+\,\log(1-\rho_{12}\rho_{21}) 
\eeq
from which we find the saddle-point equation
\beq
\frac{\partial S_{n=2}}{\partial \rho_{12}}
= 0 \quad\rightarrow \quad  \frac{\rho_{21}}{d_{12}}-\frac{\rho_{21}}{1-\rho_{12}\rho_{21}} =0
\eeq
and a similar equation for \(\rho_{21}\). This leads
to the two saddle points
\beq\label{eq:twosaddles}
\rho_{12}^{s}=\rho_{21}^{s}= 0 \quad \text{or} \quad \rho_{12}^{s}\,\rho_{21}^{s} = 1-d_{12}
\eeq
We denote them by \((0)\) and \((12)\), respectively.

The trivial saddle dominates for $0<d_{12}<1$.
Expanding the logarithm in Eq.~\eqref{eq:Sn2action} around this
saddle gives a quadratic vertex $-N\rho_{12}\rho_{21}$.
Resumming its Wick contractions with the bare
propagator $-d_{12}/N$ gives the leading term
$1/(1-d_{12})$ in Eq.~\eqref{eq:twopointlargeNc1}. Equivalently, absorbing
this vertex into the Gaussian measure shifts
$d_{12}^{-1}$ to $d_{12}^{-1}-1$, yielding the new
effective propagator
\beq
\langle\rho_{12}\rho_{21}\rangle_{(0)}
= -\frac{1}{N}\frac{d_{12}}{1-d_{12}}
= \frac{1}{N}\frac{y_{12}^2}{\langle12\rangle}\,,
\eeq
which already exhibits a ten-dimensional pole~\cite{Caron-Huot:2023wdh}. Higher-order terms in the expansion of the logarithm
generate interaction vertices that contribute to
the $1/N$ expansion of the correlator. For instance,
Wick contractions of the quartic vertex using the effective
propagator reproduce the $1/N$ correction in
Eq.~\eqref{eq:twopointlargeNc1}.

For \(d_{12}>1\) the nontrivial saddle point dominates.
Evaluating the action at this saddle gives:
\beq
e^{N S_{n=2}[\rho^s]}\,=\, e^{-N\,\left(1-\frac{1}{d_{12}}\right)}\,\left(d_{12}\right)^{N}
\eeq
To refine this approximation, we perform the Gaussian integral over radial fluctuations around the saddle point. At leading order, we find
\beq
\langle\mathcal{D}_1\mathcal{D}_2\rangle\simeq e^{-N}\sqrt{2\pi N}
\times d_{12}^{N}\times e^{\frac{N}{d_{12}}}\, 
\eeq
The first three factors reproduce the large-\(N\)
asymptotics of the maximal term in Eq.~\eqref{eq:gg-exact}.
Expanding \(e^{N/d_{12}}\) for \(1\ll N\ll d_{12}\)
gives the factor \(1/k!\) for the term of charge \(N-k\).
Thus the same saddle describes both maximal and
nonmaximal giants.

\paragraph*{\textbf{\upshape Three-point function.}}
We now probe the $(12)$ saddle with a light single-trace operator
at point $3$. To extract a single trace, we first
insert $m_3$ replicas of $\mathcal D_3$~\cite{Caron-Huot:2023wdh}.
In the dual matrix, the blocks $\rho_{i3}$ and
$\rho_{3i}$ now have dimensions $1\times m_3$ and
$m_3\times 1$, respectively, with $i=1,2$. The nonzero saddle-point values $\rho^s_{12}$ and
$\rho^s_{21}$ couple the two rows in the quadratic
part of the effective action. After rescaling the
fluctuations by $\sqrt N$, the leading-order
contribution is obtained from the Gaussian integral:
\begin{align}
\int &\frac{d\rho_{13}d\rho_{31}d\rho_{23}d\rho_{32}}{\pi^{2m_3}}\,e^{\rho_{13}\rho_{31}(\frac{1}{d_{13}}-\frac{1}{d_{12}})-\rho_{13}\rho_{32}\frac{\rho^{s}_{21}}{d_{12}}+(1\leftrightarrow2)} \nonumber\\
&\qquad=\left[\frac{d_{12}d_{23}d_{13}}{(d_{12}-1)+(d_{13}-1)(d_{23}-1)}\right]^{m_3}
\label{eq:gg-replicas}
\end{align}
The exponent \(m_3\) counts the replicas. We divide
by the free Gaussian integral \((d_{13}d_{23})^{m_3}\) and
take the replica limit \(-\partial_{m_3}|_{m_3=0}\)
to extract the single trace
\(\mathcal O_3=-\log\mathcal D_3\).%
\footnote{At several light points we extract the term
linear in each replica number, with one minus sign per
trace. In the five- and six-point top components the
leading contractions supply one replica sum per light
point. We therefore evaluate the remaining Gaussian
factor at zero replicas (Appendix~\ref{app:finite}).}
This gives
\begin{align}
\frac{\langle \mathcal{D}_1 \mathcal{D}_2\mathcal{O}_3\rangle}{\langle \mathcal{D}_1 \mathcal{D}_2\rangle } &\simeq-\log\bigg{[}\frac{d_{12}}{(d_{12}-1)+(d_{13}-1)(d_{23}-1)}\bigg{]} 
\end{align}
A similar logarithm appears in the two-point
function \(\langle\mathcal O_1\mathcal O_2\rangle
\simeq-\log(1-d_{12})\).

For maximal giants we take $y_1,y_2$ to infinity
at fixed $y_3$. The logarithm then reduces to
$\log(1+d_{13}d_{23}/d_{12})$. Expanding in small
$y_3$, we read off the correlators of individual
KK modes,
\beq
\frac{\langle \mathcal{D}_1^{(N)} \mathcal{D}_2^{(N)}\mathcal{O}_3^{(2k)}\rangle}{\langle \mathcal{D}_1^{(N)} \mathcal{D}_2^{(N)}\rangle} \simeq \frac{(-1)^{k+1}}{k}\frac{d_{13}^kd_{23}^k}{d_{12}^k} 
\eeq
with \(\mathcal O_3^{(k)}\equiv\frac1k
\operatorname{tr}[(y_3\cdot\Phi(x_3))^k]\).

We can now return to the $N$-dependent coefficients
$C_{5,1}$ and $C_{6,2}$ introduced in
Sec.~\ref{sec:finite} and evaluate them at large $N$
using the effective propagators encountered in the
two- and three-point functions. The saddle-point equations
$[(\mathbf{1}-\rho^s)^{-1}]_{ij}=\rho^s_{ij}/d_{ij}$
for $i\ne j$ admit block-diagonal solutions obtained
by combining saddles on disjoint sets of
points~\cite{Jiang:2019xdz,Budzik:2021fyh}. Taking zero, one or two
nontrivial blocks of the form~\eqref{eq:twosaddles}
gives the three cases discussed in the Introduction.

\paragraph*{\textbf{\upshape Single traces.}}
We replicate each determinant and take the replica
limit~\eqref{eq:replica} at every point to extract
single traces. In the planar regime, where their
charges are small compared to
$\sqrt{N}$~\cite{Kristjansen:2002bb,Bargheer:2019kxb},
we obtain their correlators by expanding around the
trivial saddle of the $\rho$-matrix integral. In order to evaluate $C_{4+\ell,\ell}$, 
we contract the $f_{ijk}$ insertions and the
interaction vertices generated by
$\log\det(\mathbf1-\rho)$ using the effective
propagator
$\langle\rho_{ij}\rho_{ji}\rangle_{(0)}
=\frac{1}{N}\frac{y_{ij}^2}{\langle ij\rangle}$.
At six points, the two products related by
$m\leftrightarrow n$ in Eq.~\eqref{eq:even}
contribute equally. Therefore they add up in
$P_{\rm even}$ and cancel in $P_{\rm odd}$.
We thus recover Eq.~\eqref{eq:0giants}, including
its overall normalization~\cite{Caron-Huot:2021usw},
\begin{align}
 \langle\mathbb O_1\cdots\mathbb O_5\rangle|_{\theta^4}
 &\simeq\frac{2\mathcal I_{5,1}}{N^3\prod_{i<j}\langle ij\rangle},
 \label{eq:gg-triv-five}\\
 \langle\mathbb O_1\cdots\mathbb O_6\rangle|_{\theta^8}
 &\simeq\frac{2\mathcal I_{6,2}}{N^4}
 \frac{\sum_{\rm pairings}\langle ij\rangle
             \langle kl\rangle\langle mn\rangle}
      {\prod_{i<j}\langle ij\rangle}.
 \label{eq:gg-triv-six}
\end{align}
The sum is over the same 15 pairings as in
Eq.~\eqref{eq:even}.

\paragraph*{\textbf{\upshape Two giants.}}

We consider the $(12)$ saddle of
Eq.~\eqref{eq:twosaddles} and apply the replica
limit at points $i\geq 3$ to extract single-trace
operators. The light-light propagator retains the
ten-dimensional form found at the trivial saddle,
while $\rho_{1i}$ and $\rho_{2i}$ mix as in the
three-point function. There we  only needed the
determinant of the quadratic action in
Eq.~\eqref{eq:gg-replicas}. We now need its inverse
to obtain the effective propagators with which we evaluate the matrix integrals in 
$C_{4+\ell,\ell}$ by Wick contractions at leading order in $1/N$. Undoing the rescaling of the fluctuations by
$\sqrt N$ in Eq.~\eqref{eq:gg-replicas}, we find:
\begin{equation}
 \begin{aligned}
&\big(\langle\rho_{ki}\rho_{il}\rangle\big)_{k,l=1,2}
 \simeq-\frac{\begin{pmatrix}
 d_{1i}(d_{12}-d_{2i}) & \rho^s_{12}d_{1i}d_{2i}\\
 \rho^s_{21}d_{1i}d_{2i} & d_{2i}(d_{12}-d_{1i})
 \end{pmatrix}}{N(d_{12}-d_{1i}-d_{2i}+d_{1i}d_{2i})}
 \end{aligned}
 \label{eq:giant-mixing}
\end{equation}
The pole shared by all four entries is exactly the
zero of the squared image distance in
Eq.~\eqref{eq:selfimage},
\begin{equation}
 {}[ii]=-\frac{4x_{1i}^2x_{2i}^2}{\langle12\rangle}
 (d_{12}-d_{1i}-d_{2i}+d_{1i}d_{2i}).
 \label{eq:gg-Hdiag}
\end{equation}
At six points, the sum of Wick contractions
produces a numerator involving off-diagonal
brackets $[ij]$, which generalize the diagonal
brackets $[ii]$ appearing in the effective
propagators. We define them through the combination:
\begin{equation}
 \begin{aligned}
[ij]+\langle ij\rangle
&=2\left[\frac{x_{1i}^2x_{2j}^2+x_{2i}^2x_{1j}^2}{x_{12}^2}
 -x_{ij}^2\right]\\
 &\quad-2\left[\frac{\langle1i\rangle\langle2j\rangle+
                  \langle2i\rangle\langle1j\rangle}{\langle12\rangle}
 -\langle ij\rangle\right].
 \end{aligned}
 \label{eq:gg-H}
\end{equation}
As we explain further in  Section~\ref{sec:gg-geometry}, $[ij]$
is the squared distance between $i$ and the mirror
image of $j$ across the defect defined by the
two giants.

In terms of these brackets, the two-giant correlators
take a particularly simple form. Extracting the
single traces at $i\geq3$ from $C_{5,1}$ and
$C_{6,2}$, we obtain
\begin{equation}
 \frac{\langle\mathbb D_1\mathbb D_2\mathbb O_3\cdots\mathbb O_5
  \rangle|_{\theta^4}}{\langle\mathcal D_1\mathcal D_2\rangle}
 \simeq\frac{2^7\mathcal I_{5,1}}
 {N^2(x_{12}^2\langle12\rangle)^2\prod_i[ii]\prod_{i<j}\langle ij\rangle},
 \label{eq:gg-one}
\end{equation}
\begin{equation}
 \begin{aligned}
 &\frac{\langle\mathbb D_1\mathbb D_2\mathbb O_3\cdots\mathbb O_6
  \rangle|_{\theta^8}}{\langle\mathcal D_1\mathcal D_2\rangle} &\simeq\frac{2^8\mathcal I_{6,2}}{N^3(x_{12}^2\langle12\rangle)^2}
 \frac{\sum_{i<j}\langle ij\rangle[kl]}
      {\prod_i[ii]\prod_{i<j}\langle ij\rangle}.
 \end{aligned}
 \label{eq:gg-two}
\end{equation}
The products run over the light points, and \(kl\)
is the pair complementary to \(ij\) in \(\{3,4,5,6\}\).
Thus the sum contains six terms. Each additional
trace costs a factor \(1/N\), as expected on a disk
with the giant pair as boundary.

\paragraph*{\textbf{\upshape Four giants.}} We now consider the disconnected saddle $(12)(34)$
and take the replica limit at points $i\geq 5$ to
extract single-trace operators. For each pair of giants we obtain a copy
of the mixing matrix~\eqref{eq:giant-mixing}, giving
rise to the brackets $[ij]_{12}$ and $[ij]_{34}$.
With two light insertions, we also encounter the bracket 
$[ij]_{12|34}=[ji]_{34|12}$, which represents the squared distance
between the mirror images of $i$ and $j$ across
the defects $(12)$ and $(34)$, respectively.

We first introduce the four-point correlator at Born level as: $Z_{1234}\equiv\langle\mathcal D_1\cdots\mathcal D_4
 \rangle_{(12)(34)}$ and the two-point correlators $Z_{ij}\equiv\langle\mathcal D_i\mathcal D_j\rangle_{(ij)}$. In the ratio
$Z_{1234}/(Z_{12}Z_{34})$, the contributions from
the individual giant pairs cancel. Then, at leading order in
$1/N$, integrating over the Gaussian fluctuations
connecting the two pairs gives:
\begin{align*}
 \frac{Z_{1234}}{Z_{12}Z_{34}}
 &\simeq \frac{(d_{12}d_{34})^2}{K_{4}}\,,\quad M_{ij}=\begin{pmatrix}
 1 & 1\\
 1-d_{ij} & 1
 \end{pmatrix},\\
 K_{4}&=\det\!\left[
 M_{12}\otimes M_{34}^{\mathsf T}
 -\operatorname{diag}(d_{13},d_{14},d_{23},d_{24})
 \right].
\end{align*}
In the maximal-giant limit, only the quartic terms
in the $d_{ij}$ survive in $K_4$, giving
\[
 \frac{Z_{1234}}{Z_{12}Z_{34}}\bigg{|}_{y_i\to\infty}
 \simeq
 \frac{(d_{12}d_{34})^2}
 {(d_{12}d_{34}-d_{13}d_{24})
  (d_{12}d_{34}-d_{14}d_{23})}\,.
\]
The same determinant $K_4$ appears in the loop
integrands even after normalization by $Z_{1234}$.
For general giant polarizations, we define the prefactor
\begin{equation}
 \mathcal P_{4}=
 \frac{1}{x_{12}^2x_{34}^2 K_{4}
 \displaystyle\prod_{1\leq i<j\leq 4}x_{ij}^2}\,.
 \label{eq:planes-prefactor}
\end{equation}
We then obtain the loop integrands in the form:
\begin{align}
 \frac{\left.\langle\mathbb D_1\cdots\mathbb D_4
 \mathbb O_5\rangle\right|_{\theta^4}}{Z_{1234}}
 &\simeq
 \frac{2^5\mathcal I_{5,1}\mathcal P_{4}}
 {N}\frac{1}{[55]_{12}[55]_{34}}\,,
 \label{eq:planes-one}\\[4pt]
 \frac{\left.\langle\mathbb D_1\cdots\mathbb D_4
 \mathbb O_5\mathbb O_6\rangle\right|_{\theta^8}}
 {Z_{1234}}
 &\simeq
 \frac{2^7\mathcal I_{6,2}\mathcal P_{4}}{N^2} \nonumber\\
 \MoveEqLeft[3]
 \times
 \frac{[56]_{12|34}+[56]_{34|12}
       +\mathcal W_{1234}\langle56\rangle}
 {\langle56\rangle\displaystyle\prod_{i=5,6}
 [ii]_{12}[ii]_{34}}\,,
 \label{eq:planes-two}
\end{align}
where $\mathcal W_{1234}$ depends only on the four
giants and is given in Eq.~\eqref{eq:weight}.
\paragraph*{\textbf{\upshape Two giants at three loops.}} At seven points, we evaluate the matrix integral
in Eq.~\eqref{eq:dual} directly around the trivial and two-giant
saddles. For the latter, we construct an $S_5$-symmetric
ansatz in $\langle ij\rangle$ and $[ij]$,
homogeneous of degree two in each light
embedding vector ($i\geq3$), with 40 unknown coefficients. We fix these coefficients by matching
to direct evaluations of the matrix integral at
40 kinematic points with generic polarizations.
We independently test the resulting expression
at two additional kinematic points. Only four coefficients of our ansatz are nonzero, and we obtain the following seven-point top components:
\begin{align}
 \left.\langle \mathbb O_1\cdots\mathbb O_7\rangle\right|_{\theta^{12}}
 &\simeq \frac{2\mathcal I_{7,3}}{N^5}\,
 \frac{\mathcal N^{0\text{-giant}}}
 {\displaystyle\prod_{1\le i<j\le7}\langle ij\rangle},
\nonumber\\
 \frac{\left.\langle \mathbb D_1\mathbb D_2\mathbb O_3\cdots\mathbb O_7\rangle
   \right|_{\theta^{12}}}{\langle \mathcal D_1\mathcal D_2\rangle}
 &\simeq\frac{2^8\mathcal I_{7,3}}{N^4(x_{12}^2\langle 12\rangle)^2}\,
 \frac{\mathcal N^{2\text{-giant}}}
 {\displaystyle\prod_{i=3}^7[ii]\!\!
 \prod_{3\le i<j\le7}\!\!\langle ij\rangle},
 \label{eq:seven-two-gg}
\end{align}
with the numerators:
\begin{align}
 \mathcal N^{0\text{-giant}}&=
 \langle 12\rangle^2\langle 34\rangle\langle 45\rangle\langle 56\rangle\langle 67\rangle\langle 73\rangle+251\text{ permutations},\nonumber\\[2pt]
 \mathcal N^{2\text{-giant}}&=
 2\langle 34\rangle\langle 45\rangle\langle 56\rangle[67][73]
 -2\langle 34\rangle\langle 45\rangle\langle 56\rangle\langle 67\rangle\langle 73\rangle \nonumber\\
 &\quad-\langle 34\rangle\langle 45\rangle\langle 56\rangle[63][77]
 +\langle 45\rangle^{2}\langle 36\rangle[36][77]\nonumber\\
 &\quad+S_5\text{ permutations}.
 \label{eq:TwoGiant3loops}
\end{align}
On the trivial saddle there are \(21\) choices of doubled edge and \(12\) pentagons on the remaining labels. For two giants
, the group \(S_5\) permutes only the light insertions \(3,\ldots,7\). For each of the four terms we count every distinct image once, giving \(60,12,60,30\) terms, respectively, including those displayed.

In order to obtain the three-loop integrands we extract the coefficient of \(\theta_5^4\theta_6^4\theta_7^4\) as in  Eq.~\eqref{eq:top-product}, set \(y_5=y_6=y_7=0\) and multiply by \(N^3\). The perturbative expansion includes the extra dressing
factor $(-g^2)^3/3!$.

The single-trace result reproduces the three-loop integrand of Refs.~\cite{Eden:2011we,Caron-Huot:2021usw,Bargheer:2025uai}.
For the non-trivial saddle, 
the projection of Eq.~\eqref{eq:seven-two-gg}, with numerator in Eq.~\eqref{eq:TwoGiant3loops},
 to two maximal giants and two stress-tensor multiplets agrees with Eq.~(21) of He et al.~\cite{He:2026ios}, after setting $\alpha=1$ in their expression. See also Ref.~\cite{Jiang:2023uut} for an earlier
three-loop study of this correlator. The corresponding integrated correlator was computed
using supersymmetric localization in
Refs.~\cite{Brown:2024tru,Brown:2025huy}.

\section{Geometry in embedding space and ten-dimensional symmetry}
\label{sec:gg-geometry}

We now show how a pair of giant gravitons defines
a four-dimensional conformal defect in ten dimensions,
represented by a six-plane in embedding space.
This gives a simple geometric interpretation of
the brackets in Eq.~\eqref{eq:gg-H}.
While $\langle ij\rangle$ measures the squared
distance between two points $i$ and $j$,
$[ij]$ measures the squared distance between $i$
and the mirror image of $j$ across this plane.

How does this reflection emerge from the difference
in Eq.~\eqref{eq:gg-H}? To see this, we rewrite
both terms using projectors in embedding space.

Let \(P_i\) and \(Z_i=(P_i,y_i)\) be the six- and
twelve-dimensional null embedding vectors, with
\(-2P_i\cdot P_j=x_{ij}^2\) and
\(-2Z_i\cdot Z_j=\langle ij\rangle\).
For null \(u,v\) with \(u\cdot v\ne0\), the projector
onto their span acts as
\begin{equation}
 \Pi(u,v)w=\frac{u(v\cdot w)+v(u\cdot w)}{u\cdot v}.
 \label{eq:gg-span}
\end{equation}
Let \(\mathbf1_x\) and \(\mathbf1_y\) project onto the
spacetime and internal factors, respectively.
In this notation Eq.~\eqref{eq:gg-H} becomes
\begin{equation}
 \begin{aligned}
 {}[ij]+\langle ij\rangle
 &=4P_i\cdot[\mathbf1_x-\Pi(P_1,P_2)]P_j\\
 &\quad-4Z_i\cdot[\mathbf1-\Pi(Z_1,Z_2)]Z_j .
 \end{aligned}
 \label{eq:gg-transverse}
\end{equation}
Since $Z_i=(P_i,y_i)$, every spacetime embedding
vector $p$ orthogonal
to $P_1,P_2$ gives a twelve-dimensional vector
$(p,0)$ orthogonal to $Z_1,Z_2$. The four transverse directions in the
first line of Eq.~\eqref{eq:gg-transverse} are
therefore among the ten transverse directions in
the second line. Their contributions cancel,
leaving six directions that span a plane
$\mathcal W_{12}$ with projector:
\begin{equation}
\Pi_{12}=\underbrace{\Pi(P_1,P_2)+\mathbf1_y}_{8\ \rm directions}
             -\underbrace{\Pi(Z_1,Z_2)}_{2\ \rm directions}.
 \label{eq:gg-plane}
\end{equation}
Indeed, \(Z_1,Z_2\) belong to the eight-dimensional
space spanned by \(P_1,P_2\) and the six internal
directions. Removing the span of \(Z_1,Z_2\) leaves \(\mathcal W_{12}\).
The null condition and projective
identification each remove one dimension from
\(\mathcal W_{12}\). Its projective null cone is precisely
the four-dimensional defect of the Introduction.

An alternative decomposition makes the geometry of
the six-plane more transparent. Introducing the two
mixed null vectors
\begin{equation}
 W_i=\left(P_i,\frac{y_i}{d_{12}}\right),
 \qquad i=1,2,
\end{equation}
we observe that $W_i\cdot Z_j=0$ for $i,j=1,2$.
It follows that
\begin{equation}\label{eq:2+4}
 \Pi_{12}=
 \underbrace{\Pi(W_1,W_2)}_{2\ \rm mixed}
 +\underbrace{\mathbf1_y-\Pi(y_1,y_2)}_{4\ \rm internal}.
\end{equation}
Thus $\mathcal W_{12}$ consists of four purely internal
directions orthogonal to both giant polarizations and
two directions mixing spacetime and internal coordinates.
In the maximal-giant limit, $d_{12}\to\infty$, the latter
become purely spacetime directions, $W_i\to P_i$.

\paragraph*{\textbf{\upshape Image distances.}}
We can define the reflection across the plane by:
\beq
\sigma_{12}\equiv2\Pi_{12}-\mathbf1
\eeq
It leaves the plane fixed and reverses its orthogonal
complement. Equation~\eqref{eq:gg-transverse} gives
\begin{align}
 {}[ij]+\langle ij\rangle&=-4Z_i\cdot\Pi_{12}Z_j,
 \label{eq:gg-distance}\\
 {}[ij]&=-2Z_i\cdot \sigma_{12}Z_j=(Z_i-\sigma_{12}Z_j)^2 .
 \label{eq:gg-image}
\end{align}
In particular, \([ii]=4[(\mathbf1-\Pi_{12})Z_i]^2\).
The factor of four in Eq.~\eqref{eq:selfimage} follows
because reflection doubles the normal displacement.

For four giants, relabeling \(1,2\) as \(3,4\) in
Eq.~\eqref{eq:gg-plane} gives a second projector
\(\Pi_{34}\) and reflection \(\sigma_{34}=2\Pi_{34}-\mathbf1\).
The two kinds of image distances are then
\begin{align}
 {}[ij]_{12}&=-2Z_i\cdot \sigma_{12}Z_j,\notag\\
 {}[ij]_{12|34}&=-2(\sigma_{12}Z_i)\cdot(\sigma_{34}Z_j)
             =[ji]_{34|12}.
 \label{eq:mixed-bracket}
\end{align}
We can now express the coefficient $\mathcal W_{1234}$
in Eq.~\eqref{eq:planes-two} in terms of the Gaussian
determinant $K_4$ introduced in Section~IV and the
two reflections,
\begin{equation}
 \mathcal W_{1234}
 =\frac{16R_{1234}}{x_{12}^2x_{34}^2K_4}
 -8+\tfrac12\operatorname{tr}(\sigma_{12}\sigma_{34})\,,
 \label{eq:weight}
\end{equation}
where $R_{1234}$ is the Ward polynomial defined in
Eq.~\eqref{eq:B}.

\paragraph*{\textbf{\upshape Conformal covariance.}} 

The construction of the six-plane distinguishes between spacetime and internal coordinates. However, once this plane is specified, the brackets
$[ij]$ depend on the giant pair only through the
reflection $\sigma_{12}$. In addition, while the physical embedding vectors  $Z_{i}=(P_i,y_i)$ satisfy  separate null conditions in spacetime and internal space, $P_{i}^2=y_{i}^2=0$, the bracket expressions extend to
arbitrary vectors satisfying only $Z_{i}^2=0$. Therefore, both $\langle ij\rangle$ and $[ij]$ are
manifestly invariant under the simultaneous
transformations of the twelve-dimensional embedding
vectors and the six-plane reflection:
\begin{equation}
 Z_i\mapsto gZ_i\,,\qquad
 \sigma_{12}\mapsto g\sigma_{12}g^{-1}\,,
 \qquad g\in SO(10,2).
 \label{eq:10d-action}
\end{equation}
On the other hand, at fixed defect, the unbroken
symmetry consists of those transformations $g$
that commute with $\sigma_{12}$.

For two giants, the ten-dimensional symmetry applies
to the top components of the SDYM correlators before
Lagrangian projection and integration. More precisely,
the correlators in Eqs.~\eqref{eq:gg-one},
\eqref{eq:gg-two} and in the second line of~\eqref{eq:seven-two-gg}
are conformally covariant after stripping off the
universal factor
$\mathcal I_{n,n-4}/(x_{12}^2\langle12\rangle)^2$.
The reduced correlators are homogeneous of degree
$-4$ in each light embedding vector $Z_i$, as required
to compensate for the degree $+4$ of the superconformal
invariant $\mathcal I_{n,n-4}$
(see Eqs.~\eqref{eq:top-product} and~\eqref{eq:B}).
Since the denominator has degree $n-1$ in each $Z_i$,
the numerator must have degree $n-5$. This explains
the degrees zero, one and two of the numerators at
one, two and three loops, respectively.
In Appendix~\ref{sec:gg-sugra}, we relate the same
six-plane to the sphere giant in supergravity.

Finally, for four giants, we supplement
Eq.~\eqref{eq:10d-action} with
$\sigma_{34}\mapsto g\sigma_{34}g^{-1}$.
Under this simultaneous transformation of the light
points and the two defects, the dependence on the
light insertions in Eqs.~\eqref{eq:planes-one}
and~\eqref{eq:planes-two} is covariant.
The trace in Eq.~\eqref{eq:weight} is also invariant,
since both reflections transform by conjugation.
But whether this symmetry extends to the full
integrand, including the remaining factors depending
solely on the four giants, is a question we leave
to future studies.

\section{The giant octagon}
\label{sec:gg-octagon}

We return to the two-giant correlators to consider
a ten-dimensional null limit. The reflection across the defect provides two more vertices for the two light points \(3,4\). Writing \(Z_{i'}=\sigma_{12}Z_i\),
we obtain the square:
\beq
 3\xrightarrow{\,\langle34\rangle\,}4
  \xrightarrow{\,[44]\,}4'
  \xrightarrow{\,\langle34\rangle\,}3'
  \xrightarrow{\,[33]\,}3\,,
\eeq
whose diagonals have squared length $[34]$.
Since reflection preserves $\langle34\rangle$,
the null square requires only three independent
conditions, $\langle34\rangle=[33]=[44]=0$.
Equivalently, these are $d_{34}=1$ and
$(1-d_{1i})(1-d_{2i})=1-d_{12}$ for $i=3,4$.

\begin{figure}[t]
    \centering
    \includegraphics[width=\columnwidth]{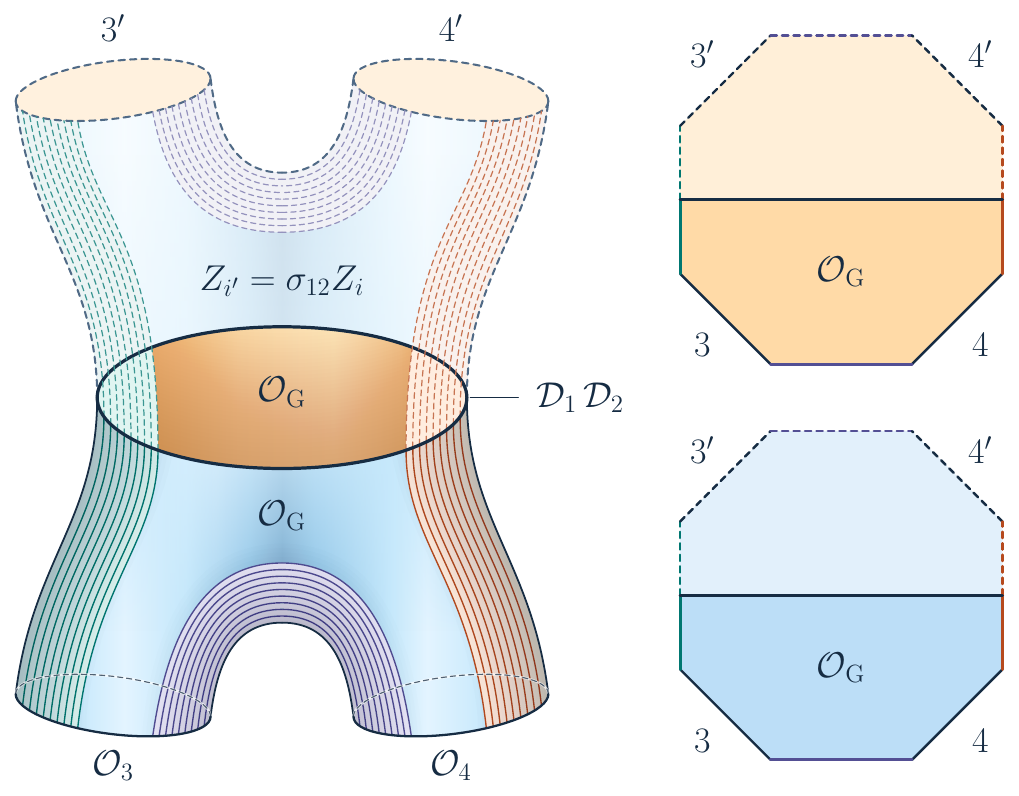}
    \caption{The three long bridges divide the pair of pants
into two shaded regions. Each region and its reflection
across the common boundary of the giant pair $(1,2)$
(thick line) form one of the two identical giant octagons
shown on the right. The dashed extensions do not
represent additional propagators.}
    \label{fig:giant-octagon}
\end{figure}

As for the ordinary octagon~\cite{Caron-Huot:2021usw,
Coronado:2018Hexagonalization,Coronado:2018Bootstrap,
Bargheer:2025ybg},
taking the simultaneous residue at the ten-dimensional poles
projects the generating function onto single-trace operators
of large $R$-charge. This limit forms a
frame of many parallel propagators connecting the two traces
to each other and each trace to the giant pair.
At fixed loop order, interactions cannot propagate
across this frame, leading to the factorization into
two identical ``giant octagons'', as illustrated in
Fig.~\ref{fig:giant-octagon}.

At each loop order let \(F\) be the leading connected
integrand for the two single traces $3$ and $4$ and the pair of giants $1$ and $2$, normalized by \(\langle\mathcal D_1
\mathcal D_2\rangle_{(12)}\). We take its residue
at fixed Lagrangian insertion points, keeping \([34]\ne0\),
\begin{equation}
 \mathcal R_{\square}[F]=\lim_{\substack{\langle34\rangle\to0\\{}[33],[44]\to0}}
 \langle34\rangle[33][44]\,F .
 \label{eq:go-res}
\end{equation}
After integrating over the Lagrangian insertion
points, we normalize the residue by its Born-level
value, obtained without insertions. We find that,
through three loops, the resulting ratio factorizes
into two identical giant octagons,
\begin{equation}
 \begin{aligned}
 \mathcal O_{\mathrm G}^{\,2}
 ={}&1-2g^2\mathcal O_{\mathrm G,1}
 +g^4(\mathcal O_{\mathrm G,1}^2
 +2\mathcal O_{\mathrm G,2})\\
 &-2g^6(\mathcal O_{\mathrm G,3}
 +\mathcal O_{\mathrm G,1}\mathcal O_{\mathrm G,2})
 +O(g^8).
 \end{aligned}
 \label{eq:go-expansion}
\end{equation}
Here $(-1)^\ell\mathcal O_{\mathrm G,\ell}$ is the
$\ell$-loop coefficient of a single giant octagon. A nontrivial test of this factorization comes from the connectivity of the Lagrangian insertions. The terms in which all insertion points remain connected define the individual giant octagon, while the remaining terms must reproduce products of lower-loop octagons.

At one loop, taking the residue in
Eq.~\eqref{eq:gg-one} cancels the denominator
factors $[33][44]\langle34\rangle$. The remaining
factors give a box integrand after the Lagrangian
projection,
\begin{equation}
 \frac{1}{[55]\langle35\rangle\langle45\rangle}
 \xrightarrow{\,y_5=0\,}
 -\frac{\langle12\rangle}{4d_{12}\prod_{i=1}^4x_{i5}^2}.
 \label{eq:go-box}
\end{equation}
At two loops the term \(\langle34\rangle[56]\) in Eq.~\eqref{eq:gg-two} vanishes in the limit \eqref{eq:go-res}. The term \([34]\langle56\rangle\) cancels the
propagator between the  two Lagrangian insertions, leaving two
independent copies of Eq.~\eqref{eq:go-box} and is equal to
\(\mathcal O_{\mathrm{G},1}^2\) after including the \(1/2!\) symmetry factor.
The remaining four terms retain \(1/\langle56\rangle\)
and give \(2\mathcal O_{\mathrm{G},2}\).

At three loops, 78 terms survive the null limit in
Eq.~\eqref{eq:TwoGiant3loops}. Of these, 12 factorize into a product of
one- and two-loop integrands. Consider for instance, the four terms
where point $5$ is isolated. Their numerators sum to
\[
 2[34]\langle56\rangle\langle57\rangle
 \sum_{\substack{i,j=3,4\\i\neq j}}
 \big(\langle i6\rangle[j7]+\langle i7\rangle[j6]\big).
\]
The factors $\langle56\rangle\langle57\rangle$
cancel the propagators connecting $5$ to $6$ and $7$.
The sum over $i,j$ is precisely the numerator of
the two-loop giant octagon. These four terms thus
give half the product of the one- and two-loop
integrands before including the symmetry factors.
The same holds when point $6$ or $7$ is isolated.
Altogether, the 12 terms contribute
\[
 -\frac{3g^6}{2\cdot 3!}
 (2\mathcal O_{\mathrm G,1})(4\mathcal O_{\mathrm G,2})
 =-2g^6\mathcal O_{\mathrm G,1}\mathcal O_{\mathrm G,2}.
\]
The remaining 66 terms keep all three insertion
points connected and contribute
$-2g^6\mathcal O_{\mathrm{G},3}$ after integration
over the Lagrangian insertion points.

Finally, at the integrated level, using the box \(g_{1234}\) and ladders
\(L_{ij;kl}\) of Eq.~\eqref{eq:go-L}, we obtain
\begingroup
\nulldelimiterspace=0pt
\medmuskip=0.5mu \thickmuskip=2mu \thinmuskip=1.5mu
\abovedisplayskip=4pt \belowdisplayskip=4pt
\begin{align}
 \mathcal O_{\mathrm{G},1}&=-\frac{\langle12\rangle[34]}{2d_{12}}\,g_{1234},\label{eq:go-one}\\
 \mathcal O_{\mathrm{G},2}&=-\frac{\langle12\rangle[34]}{2d_{12}}
 \Bigl[\frac{1-d_{12}}{d_{12}}L_{12;34}
 +\sum_{i\ne j}\frac{2d_{12}-d_{1i}-d_{2j}}{d_{12}}L_{1i;2j}\Bigr],
 \label{eq:go-two}
\end{align}
\endgroup
where the sum runs over $(i,j)=(3,4),(4,3)$.
In the maximal-giant limit, each crossed ladder acquires
weight two. But the factorization into two giant octagons
already holds at the level of the generating function,
which also includes non-maximal giants.

\section{Conclusions}

We extended the hidden ten-dimensional conformal symmetry of single-trace integrands~\cite{Caron-Huot:2021usw} to the correlators involving giant gravitons. Each pair of giant gravitons defines a four-dimensional conformal
defect in ten-dimensional space. In terms of the embedding coordinates
of these defects, the generating functions for the integrands take
a remarkably simple form. Our results can be viewed as the
gauge-theory counterpart of the structure found in
supergravity~\cite{Chen:2025yxg,Chen:2026yzm}.

Another surprising feature of our results is that correlators with
zero, two, and four giant gravitons all arise as distinct saddle points
of the same dual matrix integral. It would be interesting to explore
other, possibly subleading, saddles to see whether the ten-dimensional
structures persist and, if so, in what form.  In this context, a related question is how these structures emerge
in chiral holography~\cite{Sharma:2025ntb}, where
the saddles of the bosonic $\rho$-matrix model are
mapped to open-string vacua on the giant gravitons.

Another natural goal is
to compute the giant octagon studied here at finite coupling using
the integrability techniques developed for the ordinary
octagon~\cite{Coronado:2018Hexagonalization,Coronado:2018Bootstrap,Kostov:2019Octagon,Belitsky:2020qrm}.

Perhaps the most interesting and  important question is whether the ten-dimensional
structure uncovered here survives for even heavier operators dual to
the backreacted geometries of Lin, Lunin, and Maldacena~\cite{Lin:2004nb}.
Addressing this question would require extending our saddle-point
analysis of the dual matrix integral from finite rank to large rank.
We leave this problem for future work.

\vspace{-10pt}
\begin{acknowledgments}
We thank N.~Berkovits, S.~Caron-Huot, E.~Casali,
S.~Driezen, M.~Gaberdiel, F.~Galvagno, A.~Guevara,
A.~Holguin, A.~Houppe, N.~Ishtiaque, J.~H.~Lee,
L.~Mason, E.~Mazenc, B.~Nairz, P.~Vieira,
C.~Wen and X.~Zhou for inspiring discussions.
This study was financed, in part, by the S\~ao Paulo
Research Foundation (FAPESP), Brasil.
Process Number~\mbox{\#2026/06729-2} (F.C.). We acknowledge the use of Large Language Models (ChatGPT Astra) at various stages of the computations.
\end{acknowledgments}
\newpage
\onecolumngrid
\appendix
\begingroup
\setlength{\abovedisplayskip}{5pt plus 2pt minus 1pt}
\setlength{\belowdisplayskip}{5pt plus 2pt minus 1pt}
\setlength{\abovedisplayshortskip}{3pt plus 1pt minus 1pt}
\setlength{\belowdisplayshortskip}{4pt plus 1pt minus 1pt}
\setlength{\jot}{2pt}
\section{The top component at finite \texorpdfstring{\(N\)}{N}}\label{app:finite}
The Ward factor in Eq.~\eqref{eq:top-product} is \(B_{1234}=R_{1234}\prod_{1\le i<j\le4}x_{ij}^2\), with
\begin{equation}
R_{1234}=x_{12}^2x_{34}^2(d_{12}d_{34}-d_{13}d_{24})(d_{12}d_{34}-d_{14}d_{23})
 +(1\leftrightarrow3)+(1\leftrightarrow4).
 \label{eq:B}
\end{equation}
For the odd part of Eq.~\eqref{eq:C62} two pairings suffice. With \(E_x=\det(P_1,\ldots,P_6)\) and \(E_y=\det(y_1,\ldots,y_6)\), we find
\begin{equation}
 P_{\rm odd}=\left\{
 \frac{d_{34}d_{56}(d_{12}d_{35}d_{46}E_x-E_y)}{d_{34}d_{56}-d_{35}d_{46}}
 \big[f_{135}f_{146}f_{236}f_{245}-(5\leftrightarrow6)\big]\right\}+(4\leftrightarrow5).
 \label{eq:odd}
\end{equation}
The inner exchange acts only on the four \(f\)'s. The outer exchange acts on the entire brace and reverses both volumes. If the denominator vanishes, we can relabel the points or take the limit after integration over \(\rho\).

To fix the relative sign of the volumes, let \(\mathrm{Pl}\) denote the column of \(2\times2\) minors of a \(4\times2\) matrix in the order \((12,13,14,23,24,34)\). For twistor frames normalized by \(\det(X_i,X_j)=x_{ij}^2\) and \(\det(Y_i,Y_j)=-y_{ij}^2\)~\cite{Caron-Huot:2023wdh}, we use \(P_i=\mathrm{Pl}(X_i)\) and \(y_i=\mathrm{i}\,\mathrm{Pl}(Y_i)\). The six factors of \(\mathrm{i}\) give a minus sign in \(E_y\).

\paragraph*{\textbf{\upshape Two-loop correlator.}}
In the two-Lagrangian projection the odd part vanishes for any \(N\). After contracting the entries of \(\rho\) involving points 5 and 6, the two products of \(f\)'s in the first term of Eq.~\eqref{eq:odd} cancel. The term with \(4\leftrightarrow5\) integrates to zero because it is a sum of total derivatives in the phases of the remaining \(\rho_{ij}\).

For two maximal giants and two \(\mathbf{20}'\) operators, the \(d_{12}^{N-2}\) term in \(C_{6,2}\) gives the same relative weights for the two-loop integrals as Brown, Dorigoni and Wen find for \(U(N)\)~\cite[Eqs.~(C7) and~(C9)]{Brown:2026dhy}.

\paragraph*{\textbf{\upshape Replica limit.}}
At leading order in $1/N$, the contractions at
five and six points already supply one factor
$m_i$ per light site. The coefficient of \(\prod_i m_i\) therefore selects the remaining Gaussian normalization at \(m_i=0\). Equivalently, we divide the all-determinant top component by its full Born term on the same saddle and include one minus sign per trace.

\section{Integrated two- and four-giant correlators}\label{app:four-integrated}
We use the box and ladder integrals
\begin{equation}
 g_{1234}=\int\frac{[d5]}{\prod_{i=1}^4 x_{i5}^2},
 \qquad L_{ij;kl}=\int\frac{x_{ij}^2[d5][d6]}
 {x_{k5}^2x_{56}^2x_{l6}^2\prod_{r=5,6}(x_{ir}^2x_{jr}^2)},
 \qquad [dr]=\frac{d^4x_r}{\pi^2}.
 \label{eq:go-L}
\end{equation}
\paragraph*{\textbf{\upshape Two giants.}}
Using Eq.~\eqref{eq:go-box}, we integrate Eqs.~\eqref{eq:gg-one} and~\eqref{eq:gg-two} at finite polarizations. At two loops, terms proportional to \(x_{56}^2\) give the square of the box and the rest give ladders.
\begin{equation}
 \frac{\langle\mathcal D_1\mathcal D_2\mathcal O_3\mathcal O_4\rangle_{\rm loops}}
 {\langle\mathcal D_1\mathcal D_2\rangle}
 \simeq-\frac{16B_{1234}}{N x_{12}^4\langle12\rangle d_{12}[33][44]\langle34\rangle}
 \left[-2g^2g_{1234}+g^4\mathcal F^{(2)}+O(g^6)\right],
 \label{eq:two-integrated}
\end{equation}
\begin{equation}
 \mathcal F^{(2)}=\frac{\langle12\rangle(\langle34\rangle-[34])}{2d_{12}}\,g_{1234}^2
 +\frac{2}{d_{12}}\left[(1-d_{12}d_{34})L_{12;34}
 +\sum_{i\ne j}(2d_{12}-d_{1i}-d_{2j})L_{1i;2j}\right],
 \label{eq:two-ladders}
\end{equation}
where \((i,j)=(3,4),(4,3)\) and we used \(L_{ij;kl}=L_{kl;ij}\).
For maximal giants, we recover the kinematic dependence obtained by integrating the results of Wu, Jiang, Liu and Zhang~\cite[Eqs.~(6.13)--(6.15)]{Wu:2025ott}.

\paragraph*{\textbf{\upshape Four giants.}}
We denote by $\mathcal G$ the four-giant correlator
normalized by its Born value $Z_{1234}$ on the
$(12)(34)$ saddle. Upon Lagrangian projection,
the Ward factor $B_{1234}$ combines with the
prefactor in Eq.~\eqref{eq:planes-prefactor} to give
\[
 \omega\equiv B_{1234}\mathcal P_4
 =\frac{R_{1234}}{x_{12}^2x_{34}^2K_4}\,.
\]
For maximal giants, each insertion point $r$ contributes
\[
 \frac{1}{[rr]_{12}[rr]_{34}}
 =\frac{x_{12}^2x_{34}^2}
 {16\prod_{i=1}^4x_{ir}^2}\,.
\]
Integrating Eqs.~\eqref{eq:planes-one}
and~\eqref{eq:planes-two}, we find
\begin{equation}
 \mathcal G=1+\omega_{\rm max}x_{12}^2x_{34}^2
 \left[
 -2g^2g_{1234}
 +4g^4(L_{13;24}+L_{14;23}-L_{12;34})
 +g^4x_{12}^2x_{34}^2g_{1234}^2\,
 \frac{\mathcal W_{1234}^{\rm max}+2}{4}
 \right]+O(g^6).
 \label{eq:four-integrated}
\end{equation}
In this limit
$\Pi_{ij}^{\rm max}=\Pi(P_i,P_j)+\mathbf1_y-\Pi(y_i,y_j)$.
Using the maximal-giant limit of $K_4$ and
Eq.~\eqref{eq:weight}, we obtain
\begin{equation}
 \omega_{\rm max}=
 \frac{R_{1234}}
 {x_{12}^2x_{34}^2
 (d_{12}d_{34}-d_{13}d_{24})
 (d_{12}d_{34}-d_{14}d_{23})}\,,
 \label{eq:planes-omega}
\end{equation}
\begin{equation}
 \frac{\mathcal W_{1234}^{\rm max}+2}{4}
 =4\omega_{\rm max}
 -\tfrac14\operatorname{tr}\!
 \left[(\Pi_{12}^{\rm max}-\Pi_{34}^{\rm max})^2\right]
 =4\omega_{\rm max}-2
 +\frac{x_{13}^2x_{24}^2+x_{14}^2x_{23}^2}
 {x_{12}^2x_{34}^2}
 +\frac{y_{13}^2y_{24}^2+y_{14}^2y_{23}^2}
 {y_{12}^2y_{34}^2}\,.
 \label{eq:box-coefficient}
\end{equation}
For finite polarizations, use $\omega$ and
$\mathcal W_{1234}$ in Eq.~\eqref{eq:four-integrated},
replace both factors $x_{12}^2x_{34}^2$ by
$\langle12\rangle\langle34\rangle/(d_{12}d_{34})$,
and multiply each $L_{ij;kl}$ by
$1-(d_{ij}+d_{kl})/(2d_{12}d_{34})$.

For four maximal giants, Vescovi~\cite{Vescovi:2021fjf}
normalizes by the product of two-point functions.
Dividing his Eq.~(11) by the leading term of his
Eq.~(10) and using $F^{(1)}=x_{13}^2x_{24}^2g_{1234}$
gives
$f^{(1)}/f^{(0)}=-2\omega_{\rm max}x_{12}^2x_{34}^2g_{1234}$
in the $(12)(34)$ channel, in agreement with
Eq.~\eqref{eq:four-integrated}.  Furthermore, the OPE in the $(12)(34)$ channel
reproduces the two-loop correction
$56-24\zeta(3)$ to the squared Konishi
structure constant~\cite{Jiang:2019zig}.

\section{Comparison with supergravity}\label{sec:gg-sugra}
Our two-giant integrands and the supergravity uplift of Chen, Huang, Jiang and Zhou~\cite{Chen:2026yzm} exhibit the same ten-dimensional conformal symmetry before the orbital average. For sphere giants, the following dictionary identifies the six-plane in both descriptions.
\begin{center}
\renewcommand{\arraystretch}{1.32}
\begin{tabular*}{.96\linewidth}{@{\extracolsep{\fill}}lll@{}}
\hline
\textbf{Quantity} & \textbf{Ref.~\cite{Chen:2026yzm}} & \textbf{This work}\\
\hline
Heavy points & \(3,4\) & \(1,2\)\\
Light points & \(1,2\) & \(3,4\)\\
Light polarizations & \(\lambda_1 t_1/\sqrt{2},\,\lambda_2 t_2/\sqrt{2}\) & \(y_3,\,y_4\)\\
Light embedding vectors & \(\mathcal Z_1,\,\mathcal Z_2\) & \(Z_3,\,Z_4\)\\
Giant charge fraction & \(\eta=M_{\rm S}/N\) & \(1-1/d_{12}\quad(d_{12}>1)\)\\
Four internal directions & \(\operatorname{span}\{F_1,\ldots,F_4\}\) & \(\operatorname{span}\{y_1,y_2\}^{\perp_y}\)\\
Two mixed directions & \(E_0^{\rm S}\mp {\rm i}E_1^{\rm S}\) & \((P_{1,2},\,y_{1,2}/d_{12})\)\\
\hline
\end{tabular*}
\end{center}
The charge fraction follows from the saddle of
Eq.~\eqref{eq:gg-exact}. To see the last row,
orthogonality of $(P_1,c\,y_1)$ to $Z_2$ fixes
$c=1/d_{12}$, and similarly for point $2$.
In the frame of Eqs.~(28)--(29) of
Ref.~\cite{Chen:2026yzm}, the relative weight of
the internal component is then
$1/\sqrt{d_{12}}=\sqrt{1-\eta}$.
Thus the mixed directions agree up to normalization.
The orbital angle $\phi$ enters $\Pi_{12}$ through
the rotation $(y_1,y_2)\mapsto
(e^{{\rm i}\phi}y_1,e^{-{\rm i}\phi}y_2)$,
which leaves $d_{12}$ unchanged.
With this identification, their projector~(26)
and the contractions in their uplift~(31) take
the form
\begin{equation}
 \Pi_{\rm S}(\eta,\phi)=\Pi_{12},\qquad
 \mathcal Z_1\cdot\mathcal Z_2=-\tfrac12\langle34\rangle,\qquad
 \eta\,\mathcal Z_1\cdot\Pi_{\rm S}\mathcal Z_2
 =-\tfrac{\eta}{4}\big(\langle34\rangle+[34]\big).
 \label{eq:gg-match}
\end{equation}

\paragraph*{\textbf{\upshape Orbital average.}}
In our generating function the rotation \((y_1,y_2)\to(e^{{\rm i}\phi}y_1,e^{-{\rm i}\phi}y_2)\) multiplies each term of charges \(M_1,M_2\) by \(e^{{\rm i}(M_1-M_2)\phi}\). The Fourier modes therefore select the charge difference,
\begin{equation}
 \int_0^{2\pi}\frac{d\phi}{2\pi}\,e^{-{\rm i}q\phi}\,e^{{\rm i}(M_1-M_2)\phi}=\delta_{q,M_1-M_2}.
 \label{eq:gg-phase}
\end{equation}
The average (\(q=0\)) selects \(M_1=M_2\) and leaves the common charge summed. In Ref.~\cite{Chen:2026yzm} both giants already have the same fixed charge \(M_{\rm S}\), and Eq.~(33) averages the uplift at fixed \(\eta\). This suggests that, before averaging, their uplift may also encode correlators of giants with unequal charges through its nonzero Fourier modes, for \(M_1-M_2\) fixed at large \(N\).

\twocolumngrid
\bibliography{shortletter_refs}

@article{Caron-Huot:2023wdh,
    author = {Caron-Huot, Simon and Coronado, Frank and M{\"u}hlmann, Beatrix},
    title = "{Determinants in self-dual $ \mathcal{N} $ = 4 SYM and twistor space}",
    eprint = "2304.12341",
    archivePrefix = "arXiv",
    primaryClass = "hep-th",
    doi = "10.1007/JHEP08(2023)008",
    journal = "JHEP",
    volume = "08",
    pages = "008",
    year = "2023"
}

@article{Eden:2011we,
    author = "Eden, Burkhard and Heslop, Paul and Korchemsky, Gregory P. and Sokatchev, Emery",
    title = "{Hidden symmetry of four-point correlation functions and amplitudes in N=4 SYM}",
    eprint = "1108.3557",
    archivePrefix = "arXiv",
    primaryClass = "hep-th",
    reportNumber = "CERN-PH-TH-2011-208, DCPT-11-33, IPHT-T11-91, LAPTH-030-11",
    doi = "10.1016/j.nuclphysb.2012.04.007",
    journal = "Nucl. Phys. B",
    volume = "862",
    pages = "193--231",
    year = "2012"
}

@article{Chicherin:2015bza,
    author = "Chicherin, Dmitry and Doobary, Reza and Eden, Burkhard and Heslop, Paul and Korchemsky, Gregory P. and Sokatchev, Emery",
    title = "{Bootstrapping correlation functions in N=4 SYM}",
    eprint = "1506.04983",
    archivePrefix = "arXiv",
    primaryClass = "hep-th",
    reportNumber = "CERN-PH-TH-2015-135, DCPT-15-35, HU-EP-15-29, HU-MATH-2015-09, LAPTH-032-15, IPHT-T15-101",
    doi = "10.1007/JHEP03(2016)031",
    journal = "JHEP",
    volume = "03",
    pages = "031",
    year = "2016"
}

@article{Caron-Huot:2021usw,
    author = "Caron-Huot, Simon and Coronado, Frank",
    title = "{Ten dimensional symmetry of $ \mathcal{N} $ = 4 SYM correlators}",
    eprint = "2106.03892",
    archivePrefix = "arXiv",
    primaryClass = "hep-th",
    doi = "10.1007/JHEP03(2022)151",
    journal = "JHEP",
    volume = "03",
    pages = "151",
    year = "2022"
}

@article{Corley:2001zk,
    author = "Corley, Steve and Jevicki, Antal and Ramgoolam, Sanjaye",
    title = "{Exact correlators of giant gravitons from dual N=4 SYM theory}",
    eprint = "hep-th/0111222",
    archivePrefix = "arXiv",
    reportNumber = "BROWN-HET-1292",
    doi = "10.4310/ATMP.2001.v5.n4.a6",
    journal = "Adv. Theor. Math. Phys.",
    volume = "5",
    pages = "809--839",
    year = "2002"
}

@article{Chalmers:1996rq,
    author = "Chalmers, G. and Siegel, W.",
    title = "{The Selfdual sector of QCD amplitudes}",
    eprint = "hep-th/9606061",
    archivePrefix = "arXiv",
    reportNumber = "ITP-SB-96-29",
    doi = "10.1103/PhysRevD.54.7628",
    journal = "Phys. Rev. D",
    volume = "54",
    pages = "7628--7633",
    year = "1996"
}

@article{Jiang:2019xdz,
    author = "Jiang, Yunfeng and Komatsu, Shota and Vescovi, Edoardo",
    title = "{Structure constants in $ \mathcal{N} $ = 4 SYM at finite coupling as worldsheet g-function}",
    eprint = "1906.07733",
    archivePrefix = "arXiv",
    primaryClass = "hep-th",
    reportNumber = "CERN-TH-2019-093, Imperial-TP-EV-2019-01",
    doi = "10.1007/JHEP07(2020)037",
    journal = "JHEP",
    volume = "07",
    number = "07",
    pages = "037",
    year = "2020"
}

@article{Basso:2023bwv,
    author = "Basso, Benjamin and Tumanov, Alexander G.",
    title = "{Wilson loop duality and OPE for super form factors of half-BPS operators}",
    eprint = "2308.08432",
    archivePrefix = "arXiv",
    primaryClass = "hep-th",
    doi = "10.1007/JHEP02(2024)022",
    journal = "JHEP",
    volume = "02",
    pages = "022",
    year = "2024"
}

@article{Chen:2019gsb,
    author = "Chen, Gaoli and de Mello Koch, Robert and Kim, Minkyoo and Van Zyl, Hendrik J. R.",
    title = "{Absorption of closed strings by giant gravitons}",
    eprint = "1908.03553",
    archivePrefix = "arXiv",
    primaryClass = "hep-th",
    doi = "10.1007/JHEP10(2019)133",
    journal = "JHEP",
    volume = "10",
    pages = "133",
    year = "2019"
}

@article{Cachazo:2004kj,
    author = "Cachazo, Freddy and Svrcek, Peter and Witten, Edward",
    title = "{MHV vertices and tree amplitudes in gauge theory}",
    eprint = "hep-th/0403047",
    archivePrefix = "arXiv",
    doi = "10.1088/1126-6708/2004/09/006",
    journal = "JHEP",
    volume = "09",
    pages = "006",
    year = "2004"
}

@article{Boels:2007qn,
    author = "Boels, Rutger and Mason, L. J. and Skinner, David",
    title = "{From twistor actions to MHV diagrams}",
    eprint = "hep-th/0702035",
    archivePrefix = "arXiv",
    doi = "10.1016/j.physletb.2007.02.058",
    journal = "Phys. Lett. B",
    volume = "648",
    pages = "90--96",
    year = "2007"
}

@article{Vescovi:2021fjf,
    author = "Vescovi, Edoardo",
    title = "{Four-point function of determinant operators in $\mathcal{N}=4$ SYM}",
    eprint = "2101.05117",
    archivePrefix = "arXiv",
    primaryClass = "hep-th",
    doi = "10.1103/PhysRevD.103.106001",
    journal = "Phys. Rev. D",
    volume = "103",
    number = "10",
    pages = "106001",
    year = "2021"
}

@article{Jiang:2019zig,
    author = "Jiang, Yunfeng and Komatsu, Shota and Vescovi, Edoardo",
    title = "{Exact Three-Point Functions of Determinant Operators in Planar $N=4$ Supersymmetric Yang-Mills Theory}",
    eprint = "1907.11242",
    archivePrefix = "arXiv",
    primaryClass = "hep-th",
    doi = "10.1103/PhysRevLett.123.191601",
    journal = "Phys. Rev. Lett.",
    volume = "123",
    number = "19",
    pages = "191601",
    year = "2019"
}

@article{Chen:2026yzm,
    author = "Chen, Qi and Huang, Zhongjie and Jiang, Yunfeng and Zhou, Xinan",
    title = "{Giant Graviton Correlators: From Non-maximal to Dual, Bootstrap and Hidden Symmetry}",
    eprint = "2611.13444",
    archivePrefix = "arXiv",
    primaryClass = "hep-th",
    month = "11",
    year = "2026"
}

@article{He:2026ios,
    author = "He, Song and Shi, Canxin and Tang, Yichao and Wen, Congkao",
    title = "{Bootstrapping giant graviton correlators}",
    eprint = "2605.14281",
    archivePrefix = "arXiv",
    primaryClass = "hep-th",
    reportNumber = "QMUL-PH-26-17",
    doi = "10.1103/9nr9-5y4f",
    journal = "Phys. Rev. D",
    volume = "114",
    number = "4",
    pages = "046029",
    year = "2026"
}

@article{Bargheer:2025uai,
    author = "Bargheer, Till and Bekov, Albert and Bercini, Carlos and Coronado, Frank",
    title = "{Higher-point correlators in $ \mathcal{N}=4 $ SYM: generating functions}",
    eprint = "2509.14332",
    archivePrefix = "arXiv",
    primaryClass = "hep-th",
    reportNumber = "DESY-25-126",
    doi = "10.1007/JHEP02(2026)161",
    journal = "JHEP",
    volume = "02",
    pages = "161",
    year = "2026"
}

@article{Brown:2026dhy,
    author = "Brown, Augustus and Dorigoni, Daniele and Wen, Congkao",
    title = "{Giant Graviton Integrated Correlators at Finite Coupling and All Orders in 1/N}",
    eprint = "2603.20083",
    archivePrefix = "arXiv",
    primaryClass = "hep-th",
    reportNumber = "QMUL-PH-26-11",
    doi = "10.1103/15r8-grqb",
    journal = "Phys. Rev. Lett.",
    volume = "137",
    number = "10",
    pages = "101601",
    year = "2026"
}

@article{Wu:2025ott,
    author = "Wu, Yu and Jiang, Yunfeng and Liu, Chang and Zhang, Yang",
    title = "{All giant graviton two-point functions at two-loops}",
    eprint = "2509.23161",
    archivePrefix = "arXiv",
    primaryClass = "hep-th",
    reportNumber = "USTC-ICTS/PCFT-25-35",
    doi = "10.1007/JHEP03(2026)097",
    journal = "JHEP",
    volume = "03",
    pages = "097",
    year = "2026"
}

@article{Coronado:2018Hexagonalization,
    author = "Coronado, Frank",
    title = "{Perturbative Four-Point Functions in Planar $\mathcal{N}=4$ SYM from Hexagonalization}",
    eprint = "1811.00467",
    archivePrefix = "arXiv",
    primaryClass = "hep-th",
    doi = "10.1007/JHEP01(2019)056",
    journal = "JHEP",
    volume = "01",
    pages = "056",
    year = "2019"
}

@article{Coronado:2018Bootstrap,
    author = "Coronado, Frank",
    title = "{Bootstrapping the simplest correlator in planar $\mathcal{N}=4$ SYM at all loops}",
    eprint = "1811.03282",
    archivePrefix = "arXiv",
    primaryClass = "hep-th",
    doi = "10.1103/PhysRevLett.124.171601",
    journal = "Phys. Rev. Lett.",
    volume = "124",
    number = "17",
    pages = "171601",
    year = "2020"
}

@article{Kostov:2019Octagon,
    author = "Kostov, Ivan and Petkova, Valentina B. and Serban, Didina",
    title = "{Determinant formula for the octagon form factor in $\mathcal{N}=4$ SYM}",
    eprint = "1903.05038",
    archivePrefix = "arXiv",
    primaryClass = "hep-th",
    doi = "10.1103/PhysRevLett.122.231601",
    journal = "Phys. Rev. Lett.",
    volume = "122",
    number = "23",
    pages = "231601",
    year = "2019"
}

@article{Beisert:2010Integrability,
    author = "Beisert, Niklas and others",
    title = "{Review of AdS/CFT Integrability: An Overview}",
    eprint = "1012.3982",
    archivePrefix = "arXiv",
    primaryClass = "hep-th",
    doi = "10.1007/s11005-011-0529-2",
    journal = "Lett. Math. Phys.",
    volume = "99",
    pages = "3--32",
    year = "2012"
}

@article{Gromov:2013pga,
    author = "Gromov, Nikolay and Kazakov, Vladimir and Leurent, Sebastien and Volin, Dmytro",
    title = "{Quantum Spectral Curve for Planar $\mathcal{N}=4$ Super-Yang-Mills Theory}",
    eprint = "1305.1939",
    archivePrefix = "arXiv",
    primaryClass = "hep-th",
    doi = "10.1103/PhysRevLett.112.011602",
    journal = "Phys. Rev. Lett.",
    volume = "112",
    number = "1",
    pages = "011602",
    year = "2014"
}

@article{Arkani-Hamed:2013jha,
    author = "Arkani-Hamed, Nima and Trnka, Jaroslav",
    title = "{The Amplituhedron}",
    eprint = "1312.2007",
    archivePrefix = "arXiv",
    primaryClass = "hep-th",
    doi = "10.1007/JHEP10(2014)030",
    journal = "JHEP",
    volume = "10",
    pages = "030",
    year = "2014"
}

@article{Caron-Huot:2018kta,
    author = "Caron-Huot, Simon and Trinh, Anh-Khoi",
    title = "{All tree-level correlators in AdS$_5\times$S$^5$ supergravity: hidden ten-dimensional conformal symmetry}",
    eprint = "1809.09173",
    archivePrefix = "arXiv",
    primaryClass = "hep-th",
    doi = "10.1007/JHEP01(2019)196",
    journal = "JHEP",
    volume = "01",
    pages = "196",
    year = "2019"
}

@article{Lin:2004nb,
    author = "Lin, Hai and Lunin, Oleg and Maldacena, Juan",
    title = "{Bubbling AdS space and 1/2 BPS geometries}",
    eprint = "hep-th/0409174",
    archivePrefix = "arXiv",
    doi = "10.1088/1126-6708/2004/10/025",
    journal = "JHEP",
    volume = "10",
    pages = "025",
    year = "2004"
}

@article{Kristjansen:2002bb,
    author = "Kristjansen, C. and Plefka, J. and Semenoff, G. W. and Staudacher, M.",
    title = "{A New double scaling limit of N=4 superYang-Mills theory and PP wave strings}",
    eprint = "hep-th/0205033",
    archivePrefix = "arXiv",
    reportNumber = "AEI-2002-036",
    doi = "10.1016/S0550-3213(02)00749-6",
    journal = "Nucl. Phys. B",
    volume = "643",
    pages = "3--30",
    year = "2002"
}

@article{Bargheer:2019kxb,
    author = "Bargheer, Till and Coronado, Frank and Vieira, Pedro",
    title = "{Octagons I: Combinatorics and Non-Planar Resummations}",
    eprint = "1904.00965",
    archivePrefix = "arXiv",
    primaryClass = "hep-th",
    doi = "10.1007/JHEP08(2019)162",
    journal = "JHEP",
    volume = "08",
    pages = "162",
    year = "2019"
}

@article{Jiang:2023uut,
    author = "Jiang, Yunfeng and Wu, Yu and Zhang, Yang",
    title = "{Giant correlators at quantum level}",
    eprint = "2311.16791",
    archivePrefix = "arXiv",
    primaryClass = "hep-th",
    reportNumber = "USTC-ICTS/PCFT-23-35",
    doi = "10.1007/JHEP05(2024)345",
    journal = "JHEP",
    volume = "05",
    pages = "345",
    year = "2024"
}

@article{Chen:2026ium,
    author = "Chen, Junding and Jiang, Yunfeng and Zhou, Xinan",
    title = "{Defect approach to giant graviton dynamics}",
    eprint = "2602.13570",
    archivePrefix = "arXiv",
    primaryClass = "hep-th",
    reportNumber = "USTC-ICTS/PCFT-26-14",
    doi = "10.1088/1361-6633/ae79a4",
    journal = "Rept. Prog. Phys.",
    volume = "89",
    number = "6",
    pages = "067801",
    year = "2026"
}

@article{McGreevy:2000cw,
    author = "McGreevy, John and Susskind, Leonard and Toumbas, Nicolaos",
    title = "{Invasion of the giant gravitons from Anti-de Sitter space}",
    eprint = "hep-th/0003075",
    archivePrefix = "arXiv",
    reportNumber = "SU-ITP-00-09",
    doi = "10.1088/1126-6708/2000/06/008",
    journal = "JHEP",
    volume = "06",
    pages = "008",
    year = "2000"
}

@article{Balasubramanian:2001nh,
    author = "Balasubramanian, Vijay and Berkooz, Micha and Naqvi, Asad and Strassler, Matthew J.",
    title = "{Giant gravitons in conformal field theory}",
    eprint = "hep-th/0107119",
    archivePrefix = "arXiv",
    reportNumber = "UPR-T-943, WIS-15-01-DPP",
    doi = "10.1088/1126-6708/2002/04/034",
    journal = "JHEP",
    volume = "04",
    pages = "034",
    year = "2002"
}

@article{Gopakumar:2022djw,
    author = "Gopakumar, Rajesh and Mazenc, Edward A.",
    title = "{Deriving the simplest gauge-string duality. Part I. Open-closed-open triality}",
    eprint = "2212.05999",
    archivePrefix = "arXiv",
    primaryClass = "hep-th",
    doi = "10.1007/JHEP11(2026)195",
    journal = "JHEP",
    volume = "11",
    pages = "195",
    year = "2026"
}

@article{Budzik:2021fyh,
    author = "Budzik, Kasia and Gaiotto, Davide",
    title = "{Giant gravitons in twisted holography}",
    eprint = "2106.14859",
    archivePrefix = "arXiv",
    primaryClass = "hep-th",
    doi = "10.1007/JHEP10(2023)131",
    journal = "JHEP",
    volume = "10",
    pages = "131",
    year = "2023"
}

@article{Bargheer:2025ybg,
    author = "Bargheer, Till and Bekov, Albert and Bercini, Carlos and Coronado, Frank",
    title = "{Higher-point correlators in $\mathcal{N}=4$ SYM: ten-dimensional null polygons}",
    eprint = "2512.19780",
    archivePrefix = "arXiv",
    primaryClass = "hep-th",
    reportNumber = "DESY-25-196",
    doi = "10.1007/JHEP06(2026)176",
    journal = "JHEP",
    volume = "06",
    pages = "176",
    year = "2026"
}

@article{Chen:2025yxg,
    author = "Chen, Junding and Jiang, Yunfeng and Zhou, Xinan",
    title = "{Giant Graviton Correlators as Defect Systems}",
    eprint = "2503.22987",
    archivePrefix = "arXiv",
    primaryClass = "hep-th",
    reportNumber = "USTC-ICTS/PCFT-25-14",
    doi = "10.1103/hg9p-hblr",
    journal = "Phys. Rev. Lett.",
    volume = "135",
    number = "8",
    pages = "081602",
    year = "2025"
}

@article{Sharma:2025ntb,
    author = "Sharma, Atul and Skinner, David",
    title = "{Chiral holography}",
    eprint = "2512.04152",
    archivePrefix = "arXiv",
    primaryClass = "hep-th",
    doi = "10.1007/JHEP08(2026)202",
    journal = "JHEP",
    volume = "08",
    pages = "202",
    year = "2026"
}

@article{Belitsky:2020qrm,
    author = "Belitsky, A. V. and Korchemsky, G. P.",
    title = "{Octagon at finite coupling}",
    eprint = "2003.01121",
    archivePrefix = "arXiv",
    primaryClass = "hep-th",
    doi = "10.1007/JHEP07(2020)219",
    journal = "JHEP",
    volume = "07",
    pages = "219",
    year = "2020"
}

@article{Brown:2024tru,
    author = "Brown, Augustus and Galvagno, Francesco and Wen, Congkao",
    title = "{Exact results for giant graviton four-point correlators}",
    eprint = "2403.17263",
    archivePrefix = "arXiv",
    primaryClass = "hep-th",
    doi = "10.1007/JHEP07(2024)049",
    journal = "JHEP",
    volume = "07",
    pages = "049",
    year = "2024"
}

@article{Brown:2025huy,
    author = "Brown, Augustus and Dorigoni, Daniele and Galvagno, Francesco and Wen, Congkao",
    title = "{Universality of giant graviton correlators}",
    eprint = "2508.15657",
    archivePrefix = "arXiv",
    primaryClass = "hep-th",
    reportNumber = "QMUL-PH-25-17",
    doi = "10.1007/JHEP11(2025)034",
    journal = "JHEP",
    volume = "11",
    pages = "034",
    year = "2025"
}

@article{Chicherin:2014uca,
    author = "Chicherin, Dmitry and Doobary, Reza and Eden, Burkhard and Heslop, Paul and Korchemsky, Gregory P. and Mason, Lionel and Sokatchev, Emery",
    title = "{Correlation functions of the chiral stress-tensor multiplet in $\mathcal{N}=4$ SYM}",
    eprint = "1412.8718",
    archivePrefix = "arXiv",
    primaryClass = "hep-th",
    reportNumber = "CERN-PH-TH-2014-270, DCPT-14-79, HU-EP-14-66, IPHT-T14-242, LAPTH-239-14",
    doi = "10.1007/JHEP06(2015)198",
    journal = "JHEP",
    volume = "06",
    pages = "198",
    year = "2015"
}
\end{document}